\documentclass[conference]{IEEEtran}
\IEEEoverridecommandlockouts

\usepackage{tabularray} 
\usepackage{cite}
\usepackage{amsmath,amssymb,amsfonts}
\usepackage{algorithmic}
\usepackage{graphicx}
\graphicspath{{figures/}}
\usepackage{textcomp}
\usepackage{xcolor}
\def\BibTeX{{\rm B\kern-.05em{\sc i\kern-.025em b}\kern-.08em
    T\kern-.1667em\lower.7ex\hbox{E}\kern-.125emX}}

\usepackage{hyperref}
\hypersetup{
	colorlinks=true,
	linkcolor=blue,     
	urlcolor=blue,
	citecolor=blue,
}

\usepackage{cite} 

\begin{document}

\title{Atmospheric graph for wind power forecasting\\

\thanks{This work was supported by the CETPartnership, co-funded by the European Commission (GA N°101069750) and the French Agence Nationale de la Recherche (ANR) under grant ANR-24-CETP-0007 (project OMRES).}}

\author{\IEEEauthorblockN{Abdourahman Khaireh-Walieh}
\IEEEauthorblockA{\textit{LIS lab, UMR-7020, CNRS} \\
\textit{Aix-Marseille University}\\
Marseille, France \\
abdourahman.khaireh-walieh@lis-lab.fr}
\and
\IEEEauthorblockN{Seifeddine Ben Elghali}
\IEEEauthorblockA{\textit{LIS lab, UMR-7020, CNRS} \\
\textit{Aix-Marseille University}\\
Marseille, France \\
Seifeddine.BenElghali@lis-lab.fr}
}

\maketitle

\begin{abstract}
Graph neural networks (GNNs) have emerged as a powerful approach for wind power forecasting, with state-of-the-art methods typically representing the wind farm as a graph. However, these approaches generally require turbine-level sensing, where each turbine is equipped with dedicated sensors to capture local atmospheric conditions. In this study, we propose an atmospheric graph constructed from weather sensors shared across the wind farm, without the need for turbine-specific instrumentation. The proposed technique is best suited for relatively small wind farms and predicts power generation at hourly resolution for horizons of up to 36 hours.
\end{abstract}


\section{Introduction}

Wind energy has become one of the most rapidly expanding sources of renewable electricity worldwide, playing a crucial role in the global transition toward low-carbon energy systems \cite{rajaperumal_enhanced_2025, dhungana_machine_2025, suarez-cetrulo_wind_2022}. However, the variability and intermittency of wind introduce significant challenges for power system operation, grid stability, and energy market \cite{abbasipour_novel_2021}. Accurate wind power forecasting is therefore essential for enabling efficient integration of wind energy into modern power systems \cite{rajaperumal_enhanced_2025}. Forecasts are used for a variety of operational and planning tasks, including maintenance scheduling \cite{dhungana_machine_2025}, and energy trading \cite{suarez-cetrulo_wind_2022}.\\

Forecasting methods can be categorized into physical, statistical, artificial intelligence (AI), and hybrid approaches  \cite{abbasipour_novel_2021}. Physical methods rely on numerical weather prediction (NWP), making them less dependent on historical power data, and are sensitive to initial conditions. Statistical methods use historical data and models like ARIMA to  make predictions \cite{dhungana_machine_2025}. AI models apply complex relationships between inputs and  outputs, improving prediction accuracy. Statistical and AI methods require large amount of data while offering high accuracy. Hybrid models combine multiple AI techniques to address limitations of individual methods, enhancing forecasting capabilities \cite{wang_short-term_2023}. Despite the ability of the classical machine learning (ML) methods such as linear regression (LR), Gradient boosting (GB), and random forests (RF) to model nonlinear relationships, they often struggle to fully capture the complex temporal dynamics, spatial correlations, and nonlinear interactions that characterize wind energy systems \cite{dhungana_machine_2025}. Neural network (NN) architectures such as recurrent neural networks (RNNs) \cite{paramasivan_deep_2021} and hybrid networks combining RNN with convolutional neural networks (CNNs) \cite{wu_ultra-short-term_2021} or graph neural networks (GNN) \cite{dhungana_machine_2025} have shown strong potential for modeling time series and spatiotemporal data relevant to wind energy forecasting.\\

This study is conducted on a wind farm of six turbines, each with a capacity of 1.8 MW, located in Cyprus. The goal is to forecast the total energy production at multiple horizons. For this purpose, we optimize a neural network architecture that incorporates GNN, LSTM, and ResNet models to forecast the wind farm energy production up to a 36-hour horizon. The work is organized as follows: Section \ref{sec:Review of relevant literature} reviews the most relevant studies on deep learning for wind energy forecasting; Section \ref{sec:Wind energy forecasting methodology} details the methodology by presenting the dataset characteristics and the model architecture; Section \ref{sec:Results and discussion} analyses the results and achieved metric scores, and Section \ref{sec:Conclusion} concludes the work.

\section{relevant state-of-the-art} \label{sec:Review of relevant literature}

The studies summarized below are based on AI and DL techniques.\\

\textbf{A machine learning approach for wind turbine power forecasting for maintenance planning \cite{dhungana_machine_2025}}\\

The study presents a comparative analysis of nine ML and DL architectures, categorizing them into interpretable, explainable, and blackbox models. Within the DL domain, the study evaluates traditional blackbox architectures including Multi-layer Perceptron (MLP), RNN, Gated Recurrent Units (GRU), and Long Short-Term Memory (LSTM) networks against a more sophisticated explainable approach: the Spectral Temporal Graph Neural Network (StemGNN). Three distinct causal variable types are used for training: temporal data (cyclic representations of time), meteorological information (wind speed and direction, temperature, pressure, etc), and turbine-specific curtailment data (pitch angle and rotor speed) as well as the historical production data.\\

The experimental results show the superior predictive capabilities of the GNN. Specifically, the StemGNN model achieved the highest accuracy across multiple evaluaton metrics, including the lowest Mean Absolute Error (MAE) and the highest coefficient of determination $ R^2 $ for short-term horizons. This high performance is attributed to the model ability to discover latent graph structures between variables and model both inter-variable correlations and temporal periodicities simultaneously. While standard DL models like LSTMs and GRUs effectively managed long-term dependencies and mitigated vanishing gradient issues, they did not significantly outperform simpler models in this specific power forecasting task, suggesting that the spatial-temporal modeling offered by the GNN improves the accuracy.\\

\textbf{Spatio-temporal graph neural networks for power prediction in offshore wind farms using SCADA data \cite{daenens_spatio-temporal_2024}}\\

The paper presents a state-of-the-art deep learning approach for predicting wind turbine power output at a temporal resolution of 30 seconds. The authors represent a wind farm as a graph where turbines are nodes and edges represent line-of-sight visibility between them. Each node is associated with a vector of turbine-specific features and each edge contains geometric information such as the length and direction. The core of the methodology is a Spatio-Temporal Graph Neural Network (ST-GNN) that integrates LSTM networks to process historical time series data followed by Generalized Graph Convolution (GENConv) layers to aggregate spatial information from neighboring turbines. This architecture is specifically designed to capture the complex and non-linear dynamics of wind flow and wake effects that traditional models often fail to accurately characterize.\\

The performance of the ST-GNN model demonstrates an advancement over traditional data-driven baselines, such as the power curve binning method and MLP models. In comparative testing, the spatio-temporal GNN achieved a 30.3\% reduction in Mean Absolute Error (MAE) and a 30.5\% reduction in Mean Absolute Percentage Error (MAPE) compared to the baseline power curve method. The proposed model shows high accuracy in waked conditions, where one turbine's performance is affected by the air turbulence of another, showing a 57.4\% improvement in energy ratio error over the power curve binning method. These results highlight the efficiency of combining temporal trends and spatial interactions for high-fidelity power forecasting.\\

\textbf{Spatiotemporal physics-guided graph neural network for wind farm power prediction \cite{liu_spatiotemporal_2026}}\\

The study introduces a novel Spatio-Temporal Variational Physics-Guided Graph Neural Network (STV-PGNN). The methodology centers on a dynamic, time-varying directed graph framework that embeds a three-dimensional asymmetric double Gaussian (3D-ADG) wake analytical model directly into the neural network architecture. By using wake loss factors derived from this physical model as edge weights, the STV-PGNN ensures that the connectivity patterns between turbines reflect actual physical laws, rather than just statistical correlations.\\

A contribution of this work is the development of a spatiotemporal directed graph generation framework that captures the evolving dynamics of a wind farm under continuous, time-varying inflow conditions. The model adaptively constructs local explanatory subgraphs where node-edge relationships are updated in real-time based on turbine operational states and 3D spatial features like wind speed gradients and turbulence intensity. This integration includes a Physics-Induced Attention (PIA) module, which jointly optimizes network parameters with interpretable physical coefficients, such as the thrust coefficient and wind-shear exponent. This approach not only enhances predictive accuracy but also provides a physics-traceable decision-making process, improving the model transparency and trustworthiness.\\

The performance of the STV-PGNN is validated using long-term SCADA data from an operational wind farm in North China, outperforming pure physics-based models, standard data-driven deep learning models (like CNN-LSTM), and existing 2D hybrid models. The study found that using the main inflow wind speed as a node feature, the wake loss factor as an edge feature, and wind direction as a global feature yielded the highest accuracy. For farm-level power prediction, the optimal configuration achieved an RMSE of approximately 516.75 kW, representing a 22.4\% reduction in RMSE compared to configurations that did not use these specific physics-guided features. These results demonstrate the model superior suitability for large wind farms, particularly those with complex 3D topologies and uneven terrains where traditional planar Graph Neural Networks struggle to capture complete wake interactions.

\section{Wind energy forecasting methodology} \label{sec:Wind energy forecasting methodology}

The weather data, on-site historical data and the open weather map (OWM) forecasting, and the production history are transformed into graphs to be fed into an Spatio-Temporal GNN (ST-GNN) made up of GNN and LSTM models, the output features are concatenated with the raw input data using skip connection and the result are processed by a ResNet that predicts the final energy forecasting. The following details the data preprocessing as well as the forecasting Spatio-Tempo-ResNet GNN (STR-GNN) architecture.

\subsection{Dataset characteristics}

\begin{figure}[ht]
	\centering
	\includegraphics[width=\linewidth]{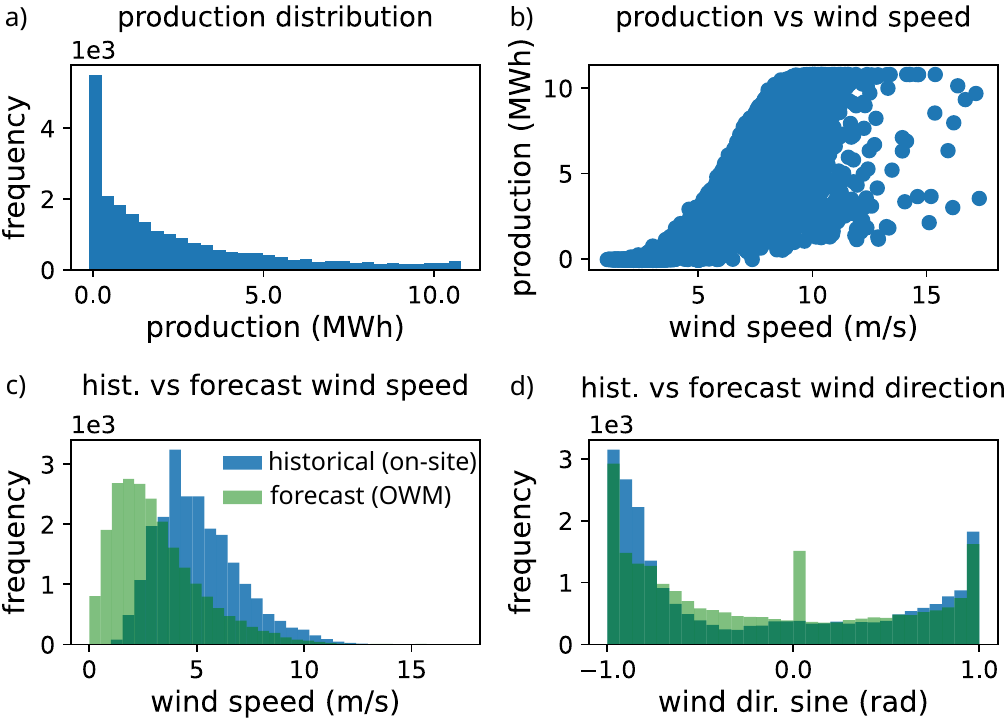}
	\caption{\small Dataset characteristics. a) The historical production distribution is right-skewed with the highest frequency in the 0 to 2.5 MWh interval. b) The power curve shows a non-linear relationship between the production and the wind speed. c) The wind speed distributions of on-site historical data versus what OWM have forecasted show a mismatch. d) The wind direction sine presents better alignment between actual history and OWM forecast than the wind speeds.}
	\label{fig:data_characteristics}
\end{figure}

\begin{table}[htbp]
	\caption{The correlation coefficients of weather variables with the production and the NWP accuracy.}
	\begin{center}
		\begin{tblr}{hlines}
			weather variable & correlation to power & mae to OWM forecast\\
			\hline
			day of year (sine) & 0.0080 & not applicable \\
			day of year (cosine) &-0.0364 & not applicable \\
			hour of day (sine) & -0.1436 & not applicable \\
			hour of day (cosine)  & 0.1895 & not applicable \\
			relative humidy	  & -0.1132 & 15.60 $\%$\\
			pressure  & -0.0949 &0.75 $hPa$ \\
			wind speed  & 0.8993 & 2.19 $m/s$ \\
			temperature  & -0.0363 & 1.87 $ ^{\circ}C$ \\
			wind direction (sine) & -0.3687 & 0.44 $rad$ \\
			wind direction (cosine) & 0.2986 & 0.52 $rad$ \\
			
		\end{tblr}
		\label{tab:corr coeff}
	\end{center}
\end{table}

\begin{figure*}[ht]
	\centering
	\includegraphics[width=\linewidth]{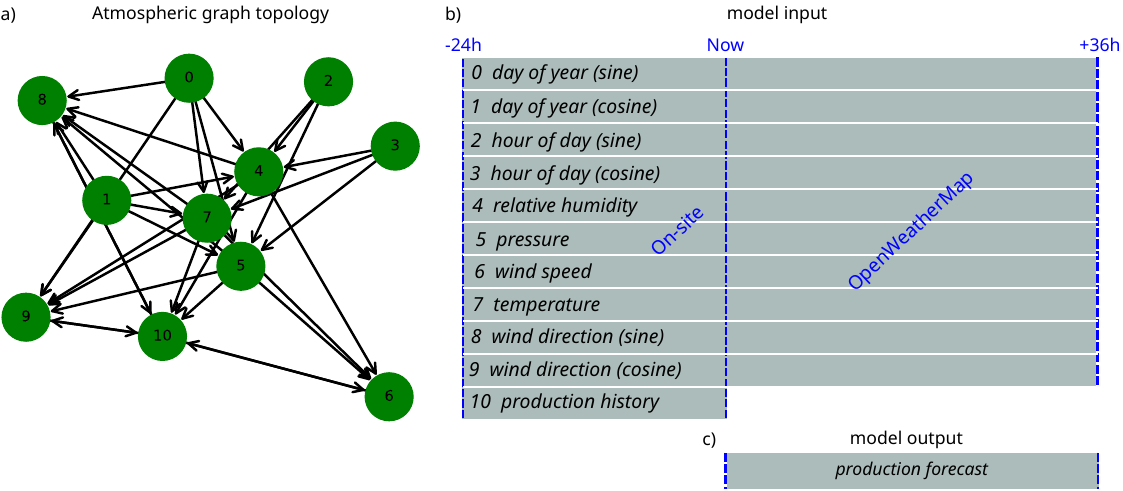}
	\caption{\small Model input and output data. The model takes as input graph data where the topology is inspired by the wind power formula. The graph nodes in a) correspond to the weather variables in b) with the same number (from 0 to 10). Three categories of information are used: the wind farm weather history of the previous 24 hours captured by on-site sensors, the corresponding production history, and the weather forecasting from OpenWeatherMap to predict, e.g, the 1h-step next 36 hours energy production.}
	\label{fig:atmospheric_graph}
\end{figure*}

The production distribution, depicted in Fig. \ref{fig:data_characteristics}a), is heavily concentrated in the lower range, with a large proportion of observations between 0 and 2.5 MWh and a maximum observed production of approximately 10.8 MWh, indicating that the wind farm operates most frequently under low to moderate generation conditions. This right-skewed distribution is a typical of wind energy systems. The relationship between wind speed and production follows the expected turbine power curve as shown in Fig. \ref{fig:data_characteristics}b), exhibiting a nonlinear increase in output at lower wind speeds followed by saturation effects at higher wind speeds, which confirms that wind speed is the primary driver of generation dynamics in the dataset. Nevertheless, we also see that energy production often remains low despite a relatively high speed. In addition, the comparison between actual and OWM-forecasted wind speeds is depicted in Fig. \ref{fig:data_characteristics}c) revealing a systematic mismatch, despite wind speed presenting the strongest correlation with the production. The forecast distribution appears to be biased, with a shift of approximately 2 m/s, suggesting a persistent bias in the numerical weather prediction input. Furthermore, wind direction, represented through its sine transformation in Fig. \ref{fig:data_characteristics}d), gets the second strongest correlation with the production as shown in Table \ref{tab:corr coeff} and shows better alignment between observed and forecasted distributions, suggesting that directional patterns are more consistently captured by the numerical weather prediction system than wind speed. These results highlight that production forecast accuracy is primarily constrained by systematic biases in wind speed predictions, while directional information is comparatively well represented.\\

The model takes as input the historical wind farm weather and production data as well as the weather forecasting data corresponding to the prediction horizon retrieved from OpenWeatherMap. The farm-specific data are collected using on-site sensors and the missing weather variables (i.e. pressure and humidity) are retrieved from Larnaca Airport, which is at 13 km from the wind farm, using the meteostat Python package. The model is trained on three categories of data: temporal, meteorological, and historical energy production. Each input sample contains the past 24 hours meteorological and production data alongside the NWP corresponding to the forecasting horizon. The temporal variables, namely \textit{day of the year} and \textit{hour of the day}, are transformed into cyclical representation using sine and cosine, this transformation enables the model to capture the natural cyclic evolution of time (e.g. 11 p.m. is closer to 1 a.m. than to 7 p.m.). The same sine and cosine transformations are applied to the \textit{wind direction} which naturally oscillates between 0 and 360°. The employed features are exhaustively listed on Fig. \ref{fig:atmospheric_graph}b) showing eight variables composed of \textit{day of the year} (sine and cosine), \textit{hour of the day} (sine and cosine), \textit{humidity}, \textit{pressure}, \textit{wind speed}, \textit{temperature}, \textit{wind direction} (sine and cosine), and \textit{historical production}. In inference mode, the model predicts, as illustrated on Fig. \ref{fig:atmospheric_graph}c), the energy production over the next horizon hours in a 1-hour resolution. As the first model of the architecture is a GNN, the data is transformed into graphs. A graph is composed of nodes and edges (connections between nodes). Each node represents an entity, while edges represent relationships or interactions between entities. Graphs are non-Euclidean data structure for machine learning as the Euclidean distances between entities of a graph do not matter \cite{zhou_graph_2020}. As seen in the litterature Section \ref{sec:Review of relevant literature}, it is common that each node in the graph represents a wind turbine and the GNN learns the geographical interdependence. However, in our study, and because the meteorological data are measured on a site-wide basis and turbine-specific data such as pitch angle and rotor speed are not available, each node represents a data variable (e.g.  \textit{wind speed}, \textit{temperature}, etc.). As illustrated in Fig. \ref{fig:atmospheric_graph}, we are considering sparse graphs where physically relevant variables are connected following the wind power formula $p = \frac{C_p}{2}\rho Av^3 $ with $C_p$ the power coefficient, $\rho$ the air density, $A$ the swept area, and $v$ the wind speed. The temporal variables influence meteorological variables (temperature, humidity, and pressure), which in turn influence wind speed and direction. The production node is directly linked to wind speed and direction, as well as the meteorological variables, due to their impact on air density $\rho$. The covered range of time by the dataset is from December 4$^{th}$, 2022 to the end of January 2026. Then, the data is split into 10\% for test, 15\% for validation, and the remaining is used for the training. The chronological order is maintained so that the model can be tested on the most recent "unseen" data.

\subsection{Forecasting model architecture}

\begin{figure}[ht]
	\centering
	\includegraphics[width=\linewidth]{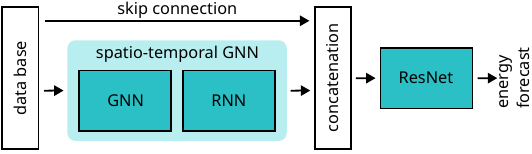}
	\caption{\small STR-GNN architecture. The input data is fed to a ST-GNN model made up of a GNN and an LSTM capturing the interactions of the weather variables and the temporal characteristics, respectively. Afterwards, the high-level features from the ST-GNN is concatenated with the initial input data to pass trough a ResNet architecture that outputs the final production forecasting.}
	\label{fig:wp_fcast_architecture}
\end{figure}

The STR-GNN depicted in Fig. \ref{fig:wp_fcast_architecture} is mainly composed of three sub-models.\\

\textbf{The GNN} is based on the Chebyshev Convolutional graph layer (ChebConv), a spectral graph convolution operator designed to aggregate features from neighboring nodes implemented in \cite{defferrard_convolutional_2017}. Traditional spectral graph convolutions require an explicit computation of the graph Laplacian eigenvectors, which is computationally expensive. To overcome this limitation, ChebConv approximates the convolutional filter using Chebyshev polynomial up to a specified degree $k$ which is set to 3 in our application. Node features transformation is performed as follows:

\begin{equation}\label{eq:ChebConv}
	X^{\prime} = \sum_{k=1}^{K}Z^{(k)} \cdot \Theta^{(k)}
\end{equation}

Where $\Theta^{(k)}$ is the learnable weight matrix assigned to $k$ neighborhood depth and $Z^{(k)}$ is computed recursively by:

\begin{align*}
	Z^{(1)} &= X\\
	Z^{(2)} &= \hat{L} \cdot X\\
	Z^{(k)} &= 2 \cdot \hat{L} \cdot Z^{(k-1)} - Z^{(k-2)}
\end{align*}

With $X$ being the input node features, and $\hat{L}$ the scaled and normalized graph Laplacian matrix. This mathematical formulation allows the layer to collect information from a multi-hop neighborhood in a single step, where the maximum hop distance corresponds directly to the polynomial degree $k$.\\

\textbf{The RNN} is based on the LSTM network, designed to process long-range dependencies of time series data enabling to capture the temporal patterns of weather features transformed by the GNN. By maintaining an internal memory, the LSTM network is effective at modeling time-series data where historical context such as temporal weather patterns and previous energy production trends are essential for accurate future predictions. The output features are concatenated with the initial input data via an skip connection.\\

\textbf{The concatenation} enables to avoid the information bottleneck that occurs in deep networks. By reintroducing the raw meteorological data and historical production directly to the ResNet input, the model ensures that high-fidelity signals (like a sudden drop in \textit{wind speed}) are not blurred by the multiple non-linear transformations of the GNN and LSTM.\\

\textbf{The ResNet} model \cite{he_deep_2016} introduced the concept of residual connections to facilitate the training of exceptionally deep neural networks. Prior to ResNet, increasing the depth of a network often led to degradation in accuracy because gradients would dissipate as they backpropagated through many layers. ResNet addresses this by allowing the network to learn a residual function $ y = F(x)+x $ rather than the direct underlying mapping $ F(x) $. By adding the original input $ x $ back to the output of a convolutional block, the network effectively learns how to refine the identity mapping. This architectural design enables the training of hundreds or even thousands of layers, leading to superior feature extraction and generalization capabilities.

\section{Results and discussion} \label{sec:Results and discussion}

\begin{table}[htbp]
	\caption{The scores of validation metrics.}
	\begin{center}
		\begin{tblr}{hlines}
			Horizon	($h$)  & 1   & 3  & 5  & 12   & 24  & 36  \\
			\hline
			$MAE$ ($MWh$) & 0.86 & 1.13 & 1.23 & 1.35 	& 1.41	 & 1.44 \\
			$nMAE$ (\%) & 7.96 & 10.47 & 11.39 & 12.53 	& 13.03 	& 13.33 \\
			$r^2$ (\%) &73.32 & 55.74 & 48.61 & 39.96	 & 36.10	& 33.86 \\
			$MSE$	 ($(MWh)^2$) &1.80 & 3.00 & 3.50 & 4.16	& 4.54	& 4.75 \\
			$RMSE$ ($MWh$) & 1.34 & 1.73 & 1.87 & 2.04	 & 2.13	&	 2.18 \\
			$MBE$ ($MWh$) & -0.12 & -0.24 & -0.38 & -0.49 & -0.54 & -0.55 \\
		\end{tblr}
		\label{tab:error metrics}
	\end{center}
\end{table}

\begin{figure}[ht]
	\centering
	\includegraphics[width=\linewidth]{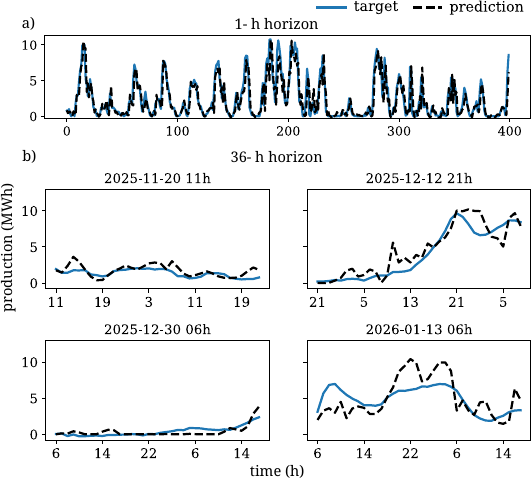}
	\caption{\small Examples of STR-GNN forecasting results. Two forecasting horizons, a) 1-hour and b) 36-hour, are shown as examples. The 1-hour corresponds to the model prediction on 400 samples where the blue line corresponds to the actual production and the black dashed one indicates the model forecasting. For the 36-hour, four randomly selected prediction cases are shown, where in each one the title is the date of the first hour of the prediction horizon.}
	\label{fig:prediction_horizon_1-36h}
\end{figure}

The forecasting results, reported in Table \ref{tab:error metrics}, indicate that the model achieves its highest level of accuracy at short prediction horizons, with a progressive degradation in performance as the forecasting horizon increases. The Mean Absolute Error (MAE) rises from 0.86 MWh at the 1-hour horizon to 1.44 MWh at the 36-hour horizon, while the Root Mean Square Error (RMSE) increases from 1.34 MWh to 2.18 MWh over the same period. A similar trend is observed for the normalized MAE (nMAE), which grows from 7.96\% to 13.33\%, demonstrating that the relative forecasting error becomes increasingly significant for longer-term predictions. Furthermore, the coefficient of determination ($r^2$) decreases from 73.32\% at 1-hour to 33.86\% at 36-hour horizon, indicating a gradual reduction in the model ability to explain the variability of wind power generation as the prediction horizon expands. This behavior is consistent with the uncertainty associated with wind energy forecasting, where atmospheric and wind dynamics become more difficult to predict accurately over longer time scales. Additionally, the consistently negative Mean Bias Error (MBE), ranging from -0.12 MWh to -0.55 MWh, indicates a systematic tendency of the model to underestimate actual wind energy production. The increasing magnitude of this negative bias with forecast horizon suggests that the model becomes progressively more conservative in its prediction bias, potentially reflecting difficulties in capturing high power generation events. The model underestimation bias can be explained by the low-range wind farm production resulting in dataset unbalances between high and low power data samples.\\

The model good performances at short horizons and degradation in long-range time scales show that the forecasting model becomes increasingly influenced by the meteorological forecasts provided by OpenWeatherMap as the prediction horizon increases, whereas the contribution of historical measurements collected from on-site sensors gradually decreases. This behavior is expected because short-term forecasts primarily benefit from the persistence and temporal continuity contained in recent local observations, which effectively capture site-specific wind dynamics and turbine operating conditions. In contrast, longer forecasting horizons rely more heavily on NWP information, since historical sensor data alone contain limited or not at all information about future atmospheric evolution beyond several hours. Consequently, any inaccuracies or spatial resolution limitations present in the OpenWeatherMap forecasts are increasingly propagated into the wind power predictions, contributing to the observed growth in the validation metrics. The declining $r^2$ values and increasing error metrics therefore suggest that the overall forecasting skill is constrained not only by the predictive model itself but also by the quality and uncertainty of the weather forecasts used as inputs. These results highlight the importance of improving meteorological forecast quality and integrating higher-resolution weather products to enhance wind energy prediction accuracy at extended horizons.\\

The proposed wind energy forecasting model achieves performance that is consistent with the current state-of-the-art benchmarks. For comparison, the normalized MAE for one-day forecasting achieved by the multiple models benchmarked in \cite{dhungana_machine_2025}, published in 2025, is from 11.5\% to 25.9\%  versus 13.03\% for the STR-GNN, indicating a satisfactory level of accuracy. Notice that the authors of \cite{dhungana_machine_2025} did not explicitly provide the scores of nMAE but we deduced it from the provided MAE score and the maximum power production of the studied wind turbine. Furthermore, the reported increasing dependence on the quality of the OpenWeatherMap weather forecasts can be seen in the randomly selected prediction samples shown in Fig. \ref{fig:prediction_horizon_1-36h}a), where the model performs well to predict the energy production 1 hour ahead, and Fig. \ref{fig:prediction_horizon_1-36h}b), showing the model performing on the 36-hour forecasting. The discrepancy magnitudes related to the horizon scales are visible in these two forecasting horizons.

\section{Conclusion} \label{sec:Conclusion}

The architecture leverages the correlation-detection of the GNN combined with the temporal patern-capturing of the LSTM and the very deep architecture-handling of the ResNet. The GNN creates a composite atmospheric state. The LSTM captures the inertia of the weather moving through the site, distinguishing between a brief gust of wind and a sustained weather front. The skip connection concatenates the LSTM latent features with the original input data. The ResNet maps the concatenated feature vector to the production forecast. While the GNN and LSTM focus on extracting features, the ResNet focuses on refining the prediction. It learns the corrections needed to translate atmospheric states into precise power production over the multi-step future horizon.

\begin{table}[ht]
	\caption{\small Model size and inference latency.}
	\begin{center}
		\begin{tblr}{hlines}
			criteria & value  \\
			\hline
			number of parameters  \hspace{1cm} &378 314  \\
			model size (MB) & 1.48  \\
			loading time (ms) & 13.39 \\
			inference latency (ms) & 3.55 \\
			max GPU memory (MB) & 60.19 
		\end{tblr}
		\label{tab:model deployment metrics}
	\end{center}
\end{table}

In general, the model achieves satisfactory results according to the state-of-the-art considering the normalized MAE metric from the recent publication in \cite{dhungana_machine_2025} (2025) where multiple forecasting models are benchmarked. On top of that, the model characteristics are depicted in Table \ref{tab:model deployment metrics} where relatively small memory usage and fast inference can be seen. Notice that the presented characteristics are those of raw PyTorch model without size optimization. These tests are performed on a NVIDIA GeForce RTX 2080 with 8 GB VRAM.\\

The model delivers accurate forecasting across multiple time horizons while offering computational efficiency in terms of memory usage and inference time. Furthermore, the model is intended to be enhanced by atmospheric modeling tools currently under development to limit inaccuracies related to weather dynamics, particularly for long time horizons, and thus further improve accuracy. On top of that, the next steps include a comparison study between the atmospheric and turbine graphs that leverages specific characteristics such as the pitch angle, power curtailment, and turbine-level weather sensors.

\small
\bibliographystyle{unsrt}
\bibliography{wp_forecast}

\end{document}